\documentclass[12pt]{article}\usepackage[hyperfootnotes=false]{hyperref}
\usepackage{epsfig}
\usepackage{float}
\usepackage{empheq}
\usepackage{bbold}

\usepackage{xspace}

\makeatletter

\@addtoreset{equation}{section}
\makeatother
 \usepackage{showlabels}
\usepackage[utf8]{inputenc}
\usepackage{amsmath}
\usepackage{caption}
\usepackage{amsmath}
\usepackage{amssymb}
\usepackage{graphicx}

\newlength{\abstractwidth}
\renewcommand{\thanks}[1]{\footnote{#1}} 

\newcommand{\be}{\begin{equation}}
\newcommand{\bea}{\begin{eqnarray}}
\newcommand{\eea}{\end{eqnarray}}
\newcommand{\beq}{\begin{equation}}
\newcommand{\ee}{\end{equation}}

	\newcommand*\widefbox[1]{\fbox{\hspace{2em}#1\hspace{2em}}}

	\def\dsp.{de Sitter space.}

	\def\simleq{\; \raise0.3ex\hbox{$<$\kern-0.75em
			\raise-1.1ex\hbox{$\sim$}}\; }
	\def\simgeq{\; \raise0.3ex\hbox{$>$\kern-0.75em
			\raise-1.1ex\hbox{$\sim$}}\; }
	
	\def\bi{\begin{itemize}}
		\def\ei{\end{itemize}}

	\def\CI{{\cal{I}}}

	\def\bsub{ \begin{subequations}
			\begin{empheq}[box=\widefbox]{align}  }
			\def\esub{ \end{empheq}
	\end{subequations}}
	
	\def\1{\(  \mathbb{1} \)}

	\def\lf{\left(}
	\def\rg{\right)}

	\def\bn{\bigskip \noindent}

	\makeatletter
	\g@addto@macro\normalsize{%
		\setlength\abovedisplayskip{10pt}
		\setlength\belowdisplayskip{20pt}
		\setlength\abovedisplayshortskip{10pt}
		\setlength\belowdisplayshortskip{20pt}
	}
	\makeatother
	
	\usepackage{color}

	\usepackage{authblk}
	\title{\Large \bf DSSYK at infinite Temperature is Dual to the `T Hooft Model: A Proof}

	\author[1,2]{\Large Leonard Susskind}
	\affil[1]{LITP and Department of Physics, Stanford University, Stanford, CA 94305-4060, USA \vspace{1em}}
	\affil[2]{Google, Mountain View, CA, USA}
	\date{}
	\usepackage{upgreek}

\begin{document}

\maketitle

\begin{abstract}
Reference \cite{MSS2026} argued for a duality between $\text{DSSYK}_{\infty}$ at $\lambda = 0$ (here denoted $\text {LOSYK}_{\infty}$) and the 't Hooft model at the Fateev--Lukyanov--Zamolodchikov (FLZ) point \cite{FLZ2009}. To prove this duality, we show that the 't Hooft--FLZ bound-state equation and the $\lambda = 0$ $\text{DSSYK}_{\infty}$ Bethe--Salpeter equation take  precisely the same form including their kinematic vertex factors and singular exchange kernel.  Consequently, their spectra of bound states (lying on an asymptotically linear Regge trajectory) exactly  match. Establishing this equivalence requires resolving subtle issues regarding the transition between von Neumann algebra types as $\lambda \to 0$, where a Type $\text{II}_1$ algebra transitions to a Type $\text{III}_1$ algebra via the spontaneous breaking of time-reversal symmetry.
\end{abstract}

\tableofcontents
\newpage

\section{Introduction and Definitions}

Although the  title of this paper refers to $\text{DSSYK}_{\infty}$,  the duality more precisely is between $\text{LOSYK}_{\infty}$ and the \text{'t Hooft--FLZ (TFLZ) model}.
There is a specific limit of the infinite-temperature complex SYK model ($\text{SYK}_{\infty}$) that lies between the standard large-$N$ limit ($N \to \infty$, $p^2$ fixed, $T_{\text{boltz}} = \infty$) and the double-scaled limit $\text{DSSYK}_{\infty}$ ($N \to \infty$, $\lambda = p^2/N$ fixed, $T_{\text{boltz}} = \infty$). 
We define $\text{LOSYK}_{\infty}$ ($\lambda = 0$, SYK at infinite temperature) by:

\bn
\it First taking the $\text{DSSYK}_{\infty}$ limit for finite $\lambda.$
 
\bn 
Then letting $\lambda \to 0$.
\rm

\bn

In terms of operator algebras, $\text{LOSYK}_{\infty}$ is not merely a trivial special case of $\text{DSSYK}_{\infty}$:
\begin{itemize}
\item \textbf{$\text{DSSYK}_{\infty}$ ($\lambda > 0$):} The von Neumann (vN) algebra consists of all bounded operators built from the SYK fermions acting finitely many times on the maximally mixed state \cite{Liu2025, CLPW2022}. Because the thermofield-double (TFD) state is maximally entangled, the algebra is \text{Type $\text{II}_1$}. Physically, this corresponds to a system in Rindler space where the horizon fluctuates due to non-zero gravitational coupling ($G \propto 1/N$).
\item \textbf{$\text{LOSYK}_{\infty}$ ($\lambda = 0$):} At $\lambda = 0$, there is a discontinuous jump \cite{Liu2025} in the algebra to \textbf{Type $\text{III}_1$}. Here $G = 0$, dynamical gravity decouples, and the background geometry is fixed. This matches the operator algebra of an ordinary non-gravitational quantum field theory---such as the 't Hooft model---in a fixed Rindler background.

In section (7) we address the question of whether, and in what sense, observable physics exhibits  a discontinuous jump at $\lambda \to 0.$
\end{itemize}

\noindent\textit{(Detailed conventions, parameter mappings, and the distinction between ensemble-averaged and unaveraged theories are collected in the Appendix.)}

\section{The Paradox of Two Temperatures}

In both de Sitter space and its holographic dual, there are two distinct notions of temperature that appear to be in tension.

\subsection{Infinite Boltzmann Temperature}
As argued by Chandrasekaran, Longo, Penington, and Witten (CLPW) \cite{CLPW2022}, any positive-energy excitation in the bulk static patch of de Sitter space lowers the total horizon entropy, making the unperturbed vacuum the state of maximum entropy. Therefore, the de Sitter vacuum is represented by the maximally mixed density matrix:
\begin{equation}
\rho = \frac{1}{Z} = \frac{1}{Z} \exp(-\beta_{\text{boltz}} H_{\text{SYK}}), \qquad Z = \text{Tr}\, 1, \qquad T_{\text{boltz}} = \infty \quad (\beta_{\text{boltz}} = 0).
\end{equation}
Expectation values are given by the normalized trace $\langle \mathcal{O} \rangle = \text{Tr}\, \mathcal{O}$, with $\text{Tr}\, 1 = 1$.

\subsection{Finite Rindler Temperature in the Semiclassical Limit}
In the semiclassical limit ($G \to 0$), dynamical gravity decouples and the bulk becomes a QFT in a fixed Rindler background. The dimensionless effective temperature is the Rindler temperature:
\begin{equation}
T_{\text{rind}} = \frac{1}{2\pi}.
\end{equation}
A thermometer at a fixed distance $d$ from the horizon records the Tolman temperature $T(d) = \sqrt{g^{00}} T_{\text{rind}} = \sqrt{g^{00}}/(2\pi)$, which reduces to $T(d) = 1/(2\pi d)$ in the flat-space limit.

\subsection{Resolution: the $\lambda \to 0$ Limit}
In $\text{DSSYK}_{\infty}$, a chord operator \cite{Berkooz2018} carries dimension $\Delta_i = p_i / p$. The interaction between two chords of weights $\Delta_1$ and $\Delta_2$ is governed by:
\begin{equation}
e^{-\Delta_1 \Delta_2 \lambda} \approx 1 - \Delta_1 \Delta_2 \lambda = 1 - p_1 p_2 G,
\end{equation}
where $G = 1/N$. For any $\lambda > 0$, dynamical gravity remains active and the vN algebra is Type $\text{II}_1$ (see section 6).

In $\text{LOSYK}_{\infty}$ ($\lambda = 0$), gravity turns off, leaving a QFT in a fixed Rindler background with a Type $\text{III}_1$ algebra. Evaluating the two-point correlation function of a chord operator $\mathcal{A}$ of dimension $\Delta$ in $\text{LOSYK}_{\infty}$ yields \cite{MS2016}:
\begin{equation}
\langle \mathcal{A}(0)\mathcal{A}(t) \rangle = \left(\frac{1}{4\cosh^2(t/2)}\right)^{2\Delta}.
\end{equation}
Continuing to imaginary time ($t = i\tau$) gives:
\begin{equation}
\langle \mathcal{A}(0)\mathcal{A}(\tau) \rangle = \left(\frac{1}{4\cos^2(\tau/2)}\right)^{2\Delta},
\end{equation}
which is strictly periodic with period $2\pi$. Thus, despite originating from a theory at $T_{\text{boltz}} = \infty$, the correlation functions of $\text{LOSYK}_{\infty}$ exhibit the exact periodicity of a QFT at the Rindler temperature\footnote{The Rindler temperature is the same as the fake-disk temperature \cite{LS2023}} $T_{\text{rind}} = 1/(2\pi)$. 

\section{The 't Hooft--FLZ Equation in Rapidity Coordinates}

\subsection{Why the FLZ Point?}
The 't Hooft model of $(1+1)$-dimensional QCD is a simple open string theory characterized by two parameters kept finite as $N \to \infty$: the string tension $$\mathcal{T} = g^2 N = \bar{g}^2 m_q^2 N$$ and the dimensionless string splitting/joining coupling $$\bar{g}^2 = g^2/m_q^2$$ where $m_q$ is the renormalized quark mass. Taking $\bar{g}^2 \to 0$ (analogous to $\lambda \to 0$ in $\text{LOSYK}_{\infty}$) while keeping $\mathcal{T}$ finite forces $m_q \to 0$. This defines the Fateev--Lukyanov--Zamolodchikov (FLZ) point \cite{FLZ2009} (note that this is distinct from the chiral limit, where the \textit{bare} quark mass $m_0$ vanishes).

In the 't Hooft model the strings are non-interacting and the meson Regge trajectory is asymptotically linear. At the FLZ point the trajectory is almost linear down to the lightest meson where the deviation from linearity is about
$20\%$. Moving away from the FLZ point in either direction, the trajectory becomes increasingly non-linear.

The FLZ point is  is especially tractable.
The reader is referred to \cite{FLZ2009} for details.

\subsection{From Light-Cone to Rapidity Coordinates}
The 't Hooft model is originally formulated in Minkowski light-cone (LC) coordinates, while $\text{LOSYK}_{\infty}$ lives in Rindler coordinates (where time is the dimensionless hyperbolic boost angle). Summing planar ladder diagrams of quarks and antiquarks exchanging gauge bosons gives the 't Hooft equation (after rescaling parameters):
\begin{equation}
M^2 \phi(x) = \frac{m_q^2}{x} + \frac{m_q^2}{1-x} - \mathcal{P}\int_0^1 dy\, \frac{\phi(y)}{(x-y)^2},
\end{equation}
where $x \in (0,1)$ is the quark longitudinal momentum fraction, $M^2$ is the squared meson mass (the eigenvalue of the LC Hamiltonian), and $\mathcal{P}$ denotes the principal value prescription.

At the FLZ point ($m_q = 0$), the single-particle kinetic terms vanish, yielding the TFLZ equation:
\begin{equation}
M^2 \phi(x) = -\mathcal{P}\int_0^1 dy\, \frac{\phi(y)}{(x-y)^2},
\end{equation}
or in time-dependent form (with LC time $\tau$):
\begin{equation}
i\frac{\partial}{\partial \tau}\phi(\tau, x) = -\mathcal{P}\int_0^1 dy\, \frac{\phi(\tau, y)}{(x-y)^2}.
\end{equation}

Crucially, the double pole $1/(x-y)^2$ as $x \to y$ does \text{not} represent short-distance physics. Because $x$ and $y$ are longitudinal momenta, the Fourier transform of $1/x^2$ gives the long-range confining potential in longitudinal spatial separation $Z$:
\begin{equation}
V(Z) = \int \frac{dx}{x^2} e^{ixZ} \sim |Z|.
\end{equation}
Any dual to the 't Hooft model must reproduce this exact double-pole singularity.

To compare with Rindler coordinates, we introduce the relative rapidity $s$ and the overall rapidity $\Sigma = \ln P^+$:
\begin{equation}
x = \frac{e^s}{1+e^s} = \frac{1}{1+e^{-s}}, 
\qquad 1-x = \frac{e^{-s}}{1+e^{-s}} \iff s = \ln\left(\frac{x}{1-x}\right),
\end{equation}
or
\be 
s=\ln{(x)} - \ln{(1-x)}.
\ee
$\Sigma$ is analogous to the center of mass coordinate in the non-relativistic two-body problem and can easily be eliminated.
The TFLZ equation becomes:
\begin{equation}
\frac{M^2}{\cosh^2(s/2)}\phi(s) = -\frac{\bar{g}^2}{\pi}\mathcal{P}\int_{-\infty}^{\infty} ds'\, \frac{\phi(s')}{\sinh^2\!\left(\frac{s-s'}{2}\right)}.
\end{equation}
To put this into standard quantum-mechanical form with a symmetric kernel, we rescale the wavefunction by defining $\tilde{\phi}(s) = \phi(s)/\cosh(s/2).$  The factor of $\cosh^{-2}(s/2)$ appears symmetrically on the right-hand side: 
\begin{equation}
M^2 \tilde{\phi}(s) = -\frac{\bar{g}^2}{\pi}\mathcal{P}\int_{-\infty}^{\infty} ds'\, \frac{\cosh(s/2)\cosh(s'/2)}{\sinh^2\!\left(\frac{s-s'}{2}\right)}\tilde{\phi}(s').
\end{equation}
In time-dependent form (suppressing overall normalization constants):
\begin{equation}
i\frac{\partial \tilde{\phi}}{\partial \tau} = -\mathcal{P}\int_{-\infty}^{\infty} ds'\, \frac{\cosh(s/2)\cosh(s'/2)}{\sinh^2\!\left(\frac{s-s'}{2}\right)}\tilde{\phi}(s').
\end{equation}

The factors $\cosh(s/2), \ \cosh(s/2) $ are  kinematic \it vertex \rm factors. They  represent the vector nature of the current that the quarks couple to. The kernel $$\frac{1}{\sinh^2\lf  \frac{s-s'}{2}  \rg}$$
is more more dynamical.

\section{The $\mathbf{LOSYK}_{\infty}$ Bethe--Salpeter Equation}

\subsection{Matching the Integral Structure}
In complex $\text{LOSYK}_{\infty}$, we consider the fermion-antifermion bilinear $\Psi(t, t') = \psi_i(t)\bar{\psi}_i(t')$ (summed over $i$). Introducing center-of-mass and relative times,
\begin{equation}
t = \tau + \frac{s}{2}, \qquad t' = \tau - \frac{s}{2},
\end{equation}
the ladder diagrams (with fermion/antifermion rails and chord rungs) yield the $\text{LOSYK}_{\infty}$ Bethe--Salpeter equation:
\begin{equation}
i\frac{\partial}{\partial \tau}\Psi(\tau, s) = -\int_{-\infty}^{\infty} ds'\, \Psi(\tau, s')\, K(s - s') \cosh\frac{s}{2}\cosh\frac{s'}{2}.
\end{equation}
Two features immediately match the TFLZ equation:
\begin{enumerate}
\item Single-fermion kinetic terms are absent, paralleling the vanishing of $m_q^2/x + m_q^2/(1-x)$ at the FLZ point.
\item The integral structure and $\cosh(s/2)\cosh(s'/2)$ vertex factors are identical, with relative time $s$ playing the role of relative rapidity.
In the TFLZ equation the kernel $K$ is given by $$ \frac{1}{\sinh^2\!\left(\frac{s - s'}{2}\right)}. $$  For the moment we leave it undetermined in LOSYK.
\end{enumerate}

\subsection{Why the Kinematic Vertex Factors?}
The vertex factors  $\cosh(s/2)\cosh(s'/2)$ are entirely kinematic and represent the fact that charges couple to the conserved vector currents.
 They are required in \text{both} theories by \text{charge conservation}.

If the vertex factors were absent, the integral kernel would depend only on $s - s'$, yielding plane-wave solutions $e^{i\omega s}$, a purely continuous spectrum, and no normalizable bound states---in particular, no normalizable $M^2 = 0$ state. However, a conserved $U(1)$ charge $Q$ requires $\langle Q(\tau)Q(0) \rangle$ to be invariant under Lorentz boosts in TFLZ, and $\langle Q(t)Q(0) \rangle$ to be constant in time in $\text{LOSYK}_{\infty}$. In the bound-state equation, this appears as a normalizable zero-mass ($M^2 = 0$) solution. With the $\cosh(s/2)\cosh(s'/2)$ factors present, the wavefunction
\begin{equation}
\tilde{\phi}_0(s) = \frac{1}{\cosh(s/2)}
\end{equation}
is normalizable. 

Note that without the vertex factors the single-rail correlation function would exponentially decay at large time. Such a behavior would violate the conservation of charge. 

The $M^2=0$ solution does not correspond to a massless bound state: it satisfies the BS equation but violates the  Dirichlet boundary conditions at $x=0, \ x=1.$  \\

\textbf{Extension to $SU(N)$ charges:} As shown by Miyashita, Sekino, and Susskind \cite{MSS2026}, this extends to the full set of $SU(N)$ fermion charges $Q_\psi^a$ as $N \to \infty$. Although the random couplings $J$ transform under $SU(N)$ at finite $N$, two effects restore exact conservation in a single unaveraged realization at $N = \infty$:
\begin{enumerate}
\item \textbf{Self-averaging:} Variances of symmetry-breaking diagnostics vanish faster than any exponential in $\sqrt{N}$.
\item \textbf{Large-$p$ suppression:} Since each $Q_\psi^a$ is a 2-fermion operator, its decay rate scales as $1/p \sim 1/\sqrt{N}$ and vanishes as $N \to \infty$.
\end{enumerate}
Thus, both $U(1)$ and $SU(N)$ charge conservation lock the $\cosh(s/2)\cosh(s'/2)$ vertex factors into place in both models.

\section{The Controversial Kernel:  Modular Conjugation}

With the structure and vertex factors matched, there is only one possible discrepancy remaining between the two equations; namely the form of the kernel $K.$ Consider the following facts:
\begin{itemize}
\item The single-rail chord exchange propagator in $\text{LOSYK}_{\infty}$ is:
\begin{equation}
G_{++}(t_1, t_2) = \frac{1}{\cosh^2\!\left(\frac{t_1 - t_2}{2}\right)}.
\end{equation}
\item The exchange kernel in the TFLZ equation is:
\begin{equation}
K(s - s') = \frac{1}{\sinh^2\!\left(\frac{s - s'}{2}\right)}.
\end{equation}
\end{itemize}
If $K(s)$ were simply equal to $G_{++}(s) = \frac{1}{\cosh^{-2}(s/2)}$ (as argued by Witten and Maldacena), it would lack the $s=0$ double pole and could not produce a long-range confining potential---ruling out a duality with TFLZ.

\subsection{Modular Conjugation and the Parameter $b$}
The Bethe--Salpeter equation lives on a Schwinger--Keldysh (SK) contour where the fermion and antifermion rails correspond to the forward ($+$) and backward ($-$) branches. To obtain the cross-rail kernel $G_{+-}$ from the single-rail propagator $G_{++}$, we must move $t_2$ to the opposite rail via  \textit{modular conjugation}.

In a two-sided system ($L$ and $R$) entangled in a thermofield-double state $|\text{TFD}\rangle$, every right-side operator $A^*(-t)$ has a left-side counterpart---the modular conjugate---$A_{L;\text{mc}}(t)$ satisfying $A^*(-t)|\text{TFD}\rangle = A_{L;\text{mc}}(t)|\text{TFD}\rangle$. Modular conjugation is given by the analytic continuation that reverses time and shifts it in the imaginary direction by $ib/2$:
\begin{equation}
A_{L;\text{mc}}(t) = A^*(-t + ib/2),
\end{equation}
where $b$ is the inverse temperature parameter.

The entire proof of the duality hinges on a single question: \text{What is the value of $b$ in $\text{LOSYK}_{\infty}$?}
\begin{itemize}
\item \text{In $\text{DSSYK}_{\infty}$ ($\lambda > 0$, Type $\text{II}_1$):} The Boltzmann temperature is infinite ($\beta_{\text{boltz}} = 0$), and the TFD state is maximally entangled. Modular conjugation is therefore trivial: $b = 0$, so $G_{+-} = G_{++}$. Witten and Maldacena's argument is correct within the Type $\text{II}_1$ theory.
\item \text{In $\text{LOSYK}_{\infty}$ ($\lambda = 0$, Type $\text{III}_1$):} The algebra is that of a QFT in a fixed Rindler background, where the inverse Rindler temperature is $\beta_{\text{rind}} = 2\pi$. Hence, $b = 2\pi$.
In section (6) we will explain the mechanism behind the transition from $b=0$ to $b=2\pi$ when
$\lambda \to 0.$ For now we will assume it.

\end{itemize}

\subsection{Exact Match of the Kernels}
Applying modular conjugation with $b = 2\pi$ shifts the relative time by $ib/2 = i\pi$, or $(t_1 - t_2)/2 \to (t_1 - t_2)/2 - i\pi/2$. Using the identity $\cosh(z - i\pi/2) = -i\sinh(z)$ (and squaring both sides) gives:
\begin{equation}
G_{+-}(t_1, t_2 + i\pi) = \frac{1}{4\cosh^2\!\left(\frac{t_1 - t_2 - i\pi}{2}\right)} = -\frac{1}{4\sinh^2\!\left(\frac{t_1 - t_2}{2}\right)}.
\end{equation}
Thus, the $\text{LOSYK}_{\infty}$ Bethe--Salpeter kernel reproduces the TFLZ confining kernel exactly. Because both kernels and vertex factors match, the bound-state spectra are identical. Since mesons in both limits are non-interacting (Gaussian), all correlation functions factorize into meson two-point functions, completing the proof of the duality between $\text{LOSYK}_{\infty}$ and TFLZ.

\section{Why $\text{b= 2}\pi$ and Spontaneous Breaking of Time Reversal}

It may seem paradoxical that a theory defined at infinite Boltzmann temperature ($\beta_{\text{boltz}} = 0$) locks onto $b = 2\pi$ rather than $b = 0$. Three mechanisms work together to make this happen. 
\begin{enumerate}
\item \text{Intrinsic $2\pi i$ periodicity:} 

Even at $\beta_{\text{boltz}} = 0$, the exact $\lambda = 0$ propagator $G(s) = \frac{1}{\cosh^{-2}(s/2)}$ is strictly periodic with imaginary period $2\pi i$.

\item \text{Mixing of sectors at $\lambda > 0$:} 
Mechanisms two and three both have to do with time-reversal symmetry and its spontaneous breaking \cite{Susskind2026}.
Consider a physical clock at the pode of de Sitter space, which can be either forward-going (FG) or backward-going (BG). 
The presence of the clocks define two sectors in 
full Hilbert space where both sectors are kept: in this full Hilbert space $b$ is not a c-number---it reverses sign under time reversal ($T$). 

For any finite $\lambda > 0$, tunneling mixes the FG and BG sectors; in a $T$-invariant state, the opposite shifts ($+2\pi$ and $-2\pi$) cancel, leaving the expectation value  $\langle b \rangle =   \text{Tr}b = 0$.

\item \text{Spontaneous Symmetry Breaking (SSB) ot time-reversal at $\lambda = 0$ \cite{Susskind2026}:} 

As $\lambda \to 0$ (and $N = \infty$), tunneling between the FG and BG sectors shuts off completely, splitting the Hilbert space into two non-communicating superselection sectors \cite{Susskind2026}. Locality (cluster decomposition) forces the physical state to reside in a single sector (say, the FG sector). This spontaneous breaking of time-reversal symmetry \cite{Susskind2026} is the unified mechanism that simultaneously promotes $b$ from a zero-average operator to the c-number; $2\pi$ in the FG sector or  $b=-2\pi$ in the BG sector. This triggers the transition from a Type $\text{II}_1$ algebra to the Type $\text{III}_1$ algebra of the 't Hooft model.
\end{enumerate}

\section{Away from $\mathbf{\lambda = 0}:$ The Continuity of Physics}

\subsection{Bounded Spectra and Screening}
Maldacena has argued that for any non-zero $\lambda > 0$ in $\text{DSSYK}_{\infty}$, the eigenvalue spectrum $a$ of a chord operator is strictly bounded;
preventing the correlation function $\text{Tr}(AA^*)$ from having the $1/\sinh^2$ singularity. 

Maldacena is correct: in $\text{DSSYK}_{\infty}$ the spectrum is indeed bounded but the actual form of the bound depends on $\lambda,$
\begin{equation}
-\frac{1}{\sqrt{\lambda}} < a < \frac{1}{\sqrt{\lambda}},
\end{equation}
In $\text{LOSYK}_{\infty}$ $\lambda \to 0$ and the bound diverges: There is no obstruction to the singularity.

Physically, turning on $\lambda > 0$ corresponds on the 't Hooft side to turning on the string-splitting coupling $\bar{g}^2 > 0$. This permits Schwinger pair production and string breaking. This 
phenomenon---well known in QCD---screens the long-range confining potential and softens the double-pole singularity. 
The boundedness for $\lambda > 0$ is therefore a  \bf ``feature, not a bug.'' \rm

\subsection{Is Physics Continuous at $\lambda = 0$?}
At $\lambda =0$ the vN algebra jumps discontinuously from Type $\text{III}_1$ to Type $\text{II}_1.$ The bound-state spectrum also jumps from a infinite tower of  Regge recurrences to a few low-lying stable bound states. However this is misleading:
 observational physics remains effectively continuous for resource-bounded observers. 
 
 For $\bar{g}^2 > 0$, excited mesons ($n > 2$) decay into the continuum but they don't disappear---they become
narrow resonances. At large level $n$, their mass and lifetime scale as:
\begin{equation}
M \sim \sqrt{n}, \qquad t(n) \sim \frac{1}{\sqrt{n}\,\bar{g}^2}.
\end{equation}
Distinguishing a metastable resonance from an exact bound state requires an energy (mass) and time satisfying $M t > 1/\bar{g}^2 \sim 1/\lambda$. 

Energy times time is action. Thus an experiment which is limited in action by
\be 
\CI < \frac{1}{\lambda}
\ee
cannot distinguish  Type $\text{II}_1$  and Type $\text{III}_1$ behaviors. At the interface  where $\CI$ goes to infinity  physics is continuous even as the vN types discontinuously change.

What is the resource are we talking about?  By the action-complexity conjecture a bound on action implies a bound on computational complexity of order $\mathcal{C} \sim 1/\lambda$. Paraphrasing Bouland, Fefferman, and Vazirani \cite{BFV2019, Susskind2020}, the distinction between vN algebra types becomes ``unfeelable'' at the border between them where $1/\lambda \to \infty.$

\section{Conclusion}
The `t Hooft-FLZ model (in Rindler coordinates) and $\text{LOSYK}_{\infty}$ share common qualitative features: a type III$_1$ operator algebra; an effective temperature equal to $1/2\pi$ or equivalently a periodicity of $2\pi$;
the existence of a closed sector of Fermion bilinear operators and a spectrum governed by a Bethe-Salpeter equation. This much is not entirely new. What this paper proves is that the two are not just similar but mathematically identical. The Bethe-Salpeter equations and therefore the bound state Regge spectra precisely match. That, together with the fact that the stringy bound states are free proves that the entire theories are identical. The implications of this duality will be discussed in a separate paper.

\section*{Acknowledgments}
This paper  resulted from discussions with Edward Witten and Juan Maldacena who argued against the duality between $\text{DSSYK}_{\infty}$ and TFLZ. Their arguments are correct for $\text{DSSYK}_{\infty},$ but not for the limit  in which the duality was originally framed \cite{MSS2026}); namely 
$\text{LOSYK}_{\infty}$ $\lambda \to 0.$   
The discussions   did  lead to a subsequent sharpening of the language, and for that I am grateful.

 I also benefited significantly from interactions with the AI model Gemini regarding von Neumann algebras, modular conjugation  (whether     
 $b=0$  or $b=2\pi.$ Gemini got it right from the beginning)  and the role of spontaneous  symmetry breaking in Section 6. Gemini was also useful in quickly doing algebra in seconds that would have taken me hours.

\appendix
\section{Conventions and Parameter Dictionary}
\begin{itemize}
\item \textbf{Energy Scale:} The single dimensionful SYK parameter $\mathcal{J}$ is set to unity ($\mathcal{J} = 1$).
\item \textbf{Complex SYK:} We work with the complex SYK model containing $N$ fermions $\psi_i$ and $N$ antifermions $\bar{\psi}_i$, with a Hamiltonian made of degree-$2p$ monomials ($p$ fermions and $p$ antifermions).
\item \textbf{Ensemble Averaging:} In the flat-space limit, variances vanish exponentially with $N$, so the ensemble-averaged (EA) and unaveraged (UA) theories coincide. The UA theory inherits the global $U(N)$ symmetry of the EA theory, which becomes a bulk gauge symmetry.
\item \textbf{Semiclassical Limit:} Used here strictly to denote the gravitational limit $G \to 0$ (where the Planck mass goes to infinity relative to all other scales and horizon backreaction vanishes), leaving a QFT on a fixed background.
\item \textbf{The Fake Disk:} As $T_{\text{boltz}} \to \infty$, the Euclidean thermal disk shrinks to zero circumference, while the ``fake disk'' \cite{LS2023} shrinks to a finite circumference of $2\pi$ (in units of $\mathcal{J} = 1$), defining the fake-disk temperature $T_{\text{fd}} = 1/(2\pi) = T_{\text{rind}}$.
\item \textbf{Parameter Dictionary:} In $(1+1)$D Yang--Mills, the coupling $g$ has dimensions of mass. Defining the dimensionless coupling $\bar{g}^2 = g^2/m_q^2$ and the dimensionless 't Hooft coupling $\bar{\alpha} = \bar{g}^2 N$ (using $\bar{\alpha}$ to avoid confusion with SYK's $\lambda$), the duality maps:
\begin{equation}
\bar{g}^2 \longleftrightarrow \lambda, \qquad \bar{\alpha} \longleftrightarrow p^2,
\end{equation}
mirroring the identical scaling relations $p^2 = \lambda N$ and $\bar{\alpha} = \bar{g}^2 N$.
\item \textbf{TFLZ vs.\ Chiral Limit:} The TFLZ point sets the \textit{renormalized} quark mass $m_q = 0$, whereas the chiral limit sets the \textit{bare} mass $m_0 = 0$. They are related by $m_q^2 = m_0^2 - g^2 N / \pi$.
\end{itemize}

Open Questions

What is $DSSYK_\infty$ dual to for  $N= \infty, \lambda>0?$

Finite N?

D=4? D=3?

\end{document}